\documentclass[preprint,pteplogo]{ptephy_v2}
\ifcsname lx@InvisibleTimes\endcsname
  \usepackage{authblk}
\else
  \usepackage{authblk-TI}
\fi
\usepackage{fontspec}
\newfontfamily\japanesefont{SAIGA-JP-Regular.otf}
\usepackage{xcolor}
\newcommand{\revisioncolor}{black}
\newcommand{\revision}[1]{{\color{\revisioncolor}#1}}
\usepackage{hyperref}
\usepackage{tikz}
\usetikzlibrary{arrows.meta}
\renewcommand{\Affilfont}{\normalfont\footnotesize\itshape}
\preprintnumber{UTHEP-830, UTCCS-P-185}
\hypersetup{pdftitle={SAIGA: Skill-Based Software Infrastructure for Automatic Differentiation in Computational Physics}}

\begin{document}

\title{SAIGA: Skill-Based Software Infrastructure for Automatic
Differentiation in Computational Physics}
% Author membership supplied by the user. Order and affiliations are provisional.
% First three names follow the arXiv abstract-page order of 2602.20516.
\author[1,2]{Yuki Nagai}
\author[3,4,5]{Akio Tomiya}
\author[6]{Hiroshi Ohno}
\author[7,8]{Tsuyoshi Okubo}
\author[9,6]{Takeshi Yamazaki}
\affil[1]{Information Technology Center, The University of Tokyo,
Kashiwa, Chiba 277-0882, Japan}
\affil[2]{Department of Advanced Materials Science, The University of Tokyo,
Kashiwa, Chiba 277-8561, Japan}
\affil[3]{Department of Information and Mathematical Sciences,
Division of Mathematical Sciences, Tokyo Woman's Christian University,
Tokyo 167-8585, Japan}
\affil[4]{RIKEN Center for Computational Science, Kobe 650-0047, Japan}
\affil[5]{Department of Physics, Kyoto University, Kyoto 606-8502, Japan}
\affil[6]{Center for Computational Sciences, University of Tsukuba,
Tsukuba, Ibaraki 305-8577, Japan}
\affil[7]{Department of Physics, Niigata University, Niigata 950-2181, Japan}
\affil[8]{Department of Physics, The University of Tokyo, Tokyo 113-0033, Japan}
\affil[9]{Institute of Pure and Applied Sciences, University of Tsukuba, Tsukuba, Ibaraki 305-8571, Japan}

\begin{abstract}
\revision{We introduce SAIGA (Scalable Automatic In-place Gradient
Architecture), a skill-based infrastructure that enables coding agents
to add automatic differentiation to existing codes designed for
large-scale MPI simulations and test the resulting derivatives.
We demonstrate SAIGA in TeNeS and Bridge++, two MPI-parallel C++ codes,
and in a serial calculation with the Fortran Lattice Tool Kit, with
codebases ranging from about 16,000 to 221,000 lines.
Enzyme differentiates local C++ and Fortran routines at the LLVM level,
including in-place array updates.
SAIGA supplies reusable rules for MPI communication and converged
solutions, together with procedures for testing derivatives of the
original energy or action.
The resulting implementations compute tensor-network energy gradients
and fermion-action derivatives, verified against finite differences.
In Bridge++, the agent also chose a modification of the fermion operator
and ran MPI-parallel hybrid Monte Carlo with the force obtained by
automatic differentiation.
The simulations run as compiled numerical code without further
language-model calls.}
\end{abstract}

% Subject indices remain provisional until the submission venue is selected.
\subjectindex{A20, A22, B01}
\maketitle

\section{Introduction}
\label{sec:introduction}
Automatic differentiation (AD) lets researchers change a machine-learning
model and train it with the gradient of the revised loss
\cite{baydin2018ad}. Reverse mode propagates derivatives from the scalar
loss back to all the model parameters. \revision{In lattice field theory,
hybrid Monte Carlo (HMC) samples field configurations with weights
determined by the lattice action. It proposes new configurations using
a force calculated from the derivative of the action with respect to
the fields. When the action is modified, the force must be computed
from the revised action. \revision{The force is usually implemented
from an expression derived by hand for each action. With stout
smearing \cite{morningstar2004stout}, for example, this expression
contains the derivative of a matrix exponential at every smearing
step.} Likewise, variational optimization uses the
energy gradient with respect to the parameters of the trial state.}
Computing these derivatives from the action or energy would
let a researcher explore such changes without deriving a separate
gradient formula for each one. \revision{For HMC with stout smearing,
Ref.~\cite{nagai2026llvm} computed the force in this way by
LLVM-level AD.}

Enzyme makes automatic differentiation available to existing C++ and
Fortran routines through their common LLVM intermediate representation
\cite{moses2020enzyme}. Clang and Flang compile the two languages into
this representation. \revision{From the representation of a routine,
Enzyme generates a new function that computes its derivative. The
compiler optimizes this function and translates it into machine code
together with the rest of the program.}
Enzyme also supports in-place array updates, so numerical kernels
that reuse their working storage can be differentiated.

In high-performance computing (HPC), the derivative of a single
observable can depend on data held by many processes. Codes designed
for supercomputers distribute fields using the Message Passing
Interface (MPI), and a local calculation may use values received from
another process. For example, when an action term uses a gauge link
received from a neighboring process, its contribution to the force
must travel back to the process that owns the link and be added to
the contributions already there \cite{schanen2010mpi}.
\revision{Enzyme supports differentiation of MPI-parallel programs
\cite{moses2022parallel}. In the present integrations, we register
explicit derivative rules at the applications' communication and
distributed-tensor interfaces. This places ownership and accumulation
in those rules, while Enzyme differentiates the surrounding numerical
operations.}

\revision{A coding agent is a language-model-based system that can inspect
and modify source code and use software tools to compile and test it
\cite{hou2026recursive}. When asked to differentiate a physical observable,
it must determine how the converged solutions entering that observable
respond to changes in the inputs.}
An energy evaluated after an iterative solve depends on the converged
state as well as on the parameters supplied to the solver. Holding that
state fixed gives only part of the energy response. \revision{Deciding}
what to recompute in a test requires knowing which
dependence the physical calculation includes.

SAIGA (Scalable Automatic In-place Gradient Architecture) packages
numerical rules and tests for integrating local derivatives into a
distributed simulation as a reusable agent skill. \revision{An agent skill
is a reusable set of written instructions that a coding agent consults
while carrying out a task. These instructions can refer to supporting
documents and executable scripts \cite{kassis2026skills,ni2026trace2skill}.}
We use this form to record
how contributions from different processes are accumulated, how
converged solutions enter a derivative, and which test conditions reveal
errors in these operations. A researcher can specify these conditions
before choosing the next Hamiltonian or lattice action. The derivative must predict how the original observable
changes after a perturbation, including any new solve, and that
prediction must survive a change of MPI partition. \revision{SAIGAcore
v0.1 is publicly available\footnote{\url{https://github.com/cometscome/SAIGAcore/releases/tag/v0.1}}
and contains the \texttt{saiga-development} skill, the rules it refers to,
and their executable tests.}

We tested SAIGA in the MPI-parallel C++ codes TeNeS and Bridge++, and
in a serial Fortran calculation with the Lattice Tool Kit (LTK).
TeNeS represents a quantum state on an infinite \revision{two-dimensional} lattice by repeating
a unit cell of tensors \cite{motoyama2022tenes, MotomayaOYMAKK2025}. We asked for its energy
gradient with the tensor environment still distributed across MPI
ranks. Changing a site tensor also changes the environment to which
the iterative calculation converges, and its response contributes
to the gradient \cite{Corboz2016,VanderstraetenHCV2016,liao2019tensor,francuz2025stable}.
Bridge++ uses the gradient of a lattice action to propose new gauge
configurations in HMC \cite{akahoshi2021bridge}. We asked for a
modification whose force the existing routine would miss, leaving
the operator to the agent. In LTK \cite{choe2002ltk}, we varied the
clover coefficient at fixed gauge field to determine how the action
responds when a correction to the Wilson operator is first turned on.

\section{The SAIGA development skill}
\label{sec:architecture}
\begin{figure}[!tbp]
\centering
\begin{tikzpicture}[
  box/.style={draw,align=center,text width=3.5cm,minimum height=1.8cm,
    inner sep=5pt,font=\footnotesize},
  flow/.style={-{Stealth[length=2mm]},semithick},
  note/.style={font=\scriptsize,align=center}]
\node[anchor=west,font=\small\bfseries] at (-1.95,0.35)
  {(a) Development};
\node[box] (researcher) at (0,-1.0)
  {Researcher\\Scientific target\\and existing code};
\node[box] (agent) at (4.3,-1.0)
  {Coding agent\\Inspect, implement,\\build, and validate};
\node[box] (resources) at (8.6,-1.0)
  {\begin{minipage}[c]{1.05cm}
     \centering
     % Display only the central logo; preserve the supplied PNG unchanged.
     \includegraphics[width=1.05cm,trim=440bp 410bp 440bp 430bp,clip]
       {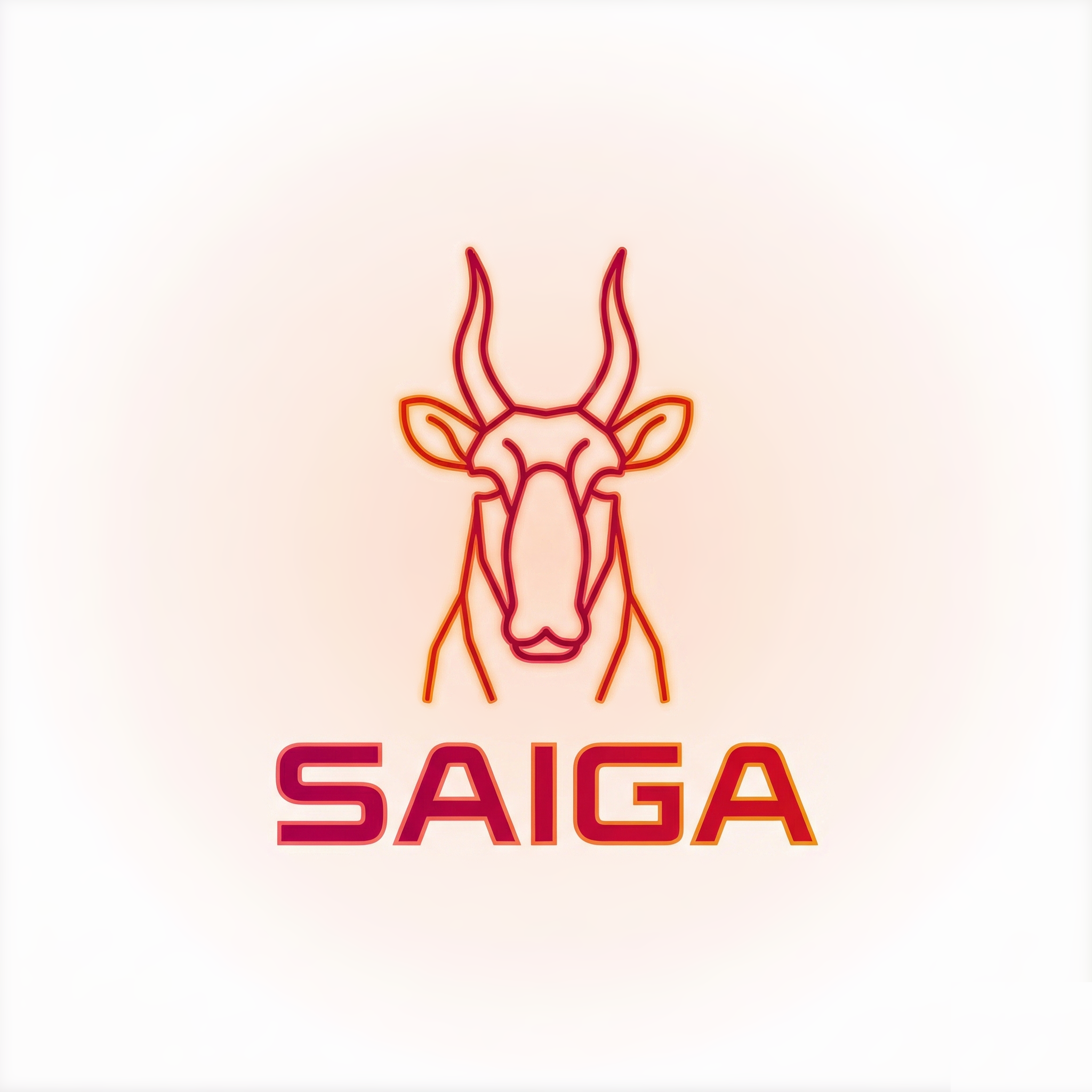}
   \end{minipage}\hfill
   \begin{minipage}[c]{2.25cm}
     \centering\footnotesize
     SAIGA\\Integration skills\\Numerical contracts\\Components and tests
   \end{minipage}};
\draw[flow] (researcher) -- (agent);
\draw[flow] (resources) -- (agent);
\node[box,text width=8.2cm,minimum height=0.95cm] (integration) at (4.3,-3.9)
  {Compiled application\\Local AD, communication, and solver response};
\draw[flow] (agent) -- (integration);
\draw[dashed] (-1.95,-4.75) -- (10.55,-4.75);
\node[anchor=west,font=\small\bfseries] at (-1.95,-5.15)
  {(b) One boundary value in a Bridge++ halo exchange};
\node[box,text width=3.7cm] (owner) at (0.45,-6.75)
  {Owning rank\\Local contribution $a$\\Expected total $a+b$};
\node[box,text width=3.7cm] (neighbor) at (8.15,-6.75)
  {Neighboring rank\\Local calculation uses the copy\\Contribution $b$};
\draw[flow] ([yshift=3mm]owner.east) -- node[note,above]{copy field value}
  ([yshift=3mm]neighbor.west);
\draw[flow] ([yshift=-3mm]neighbor.west) -- node[note,below]{return $b$}
  ([yshift=-3mm]owner.east);
\end{tikzpicture}
\caption{Using the SAIGA skill to differentiate an existing application.
(a) The coding agent uses the skill during development. The simulation
subsequently evaluates derivatives in compiled code.
(b) The Bridge++ communication test starts with $a\ne0$ on the owning
rank. Replacing $a$ with the returned contribution $b$ would lose the
part of the derivative already computed there.}
\label{fig:saiga-architecture}
\end{figure}
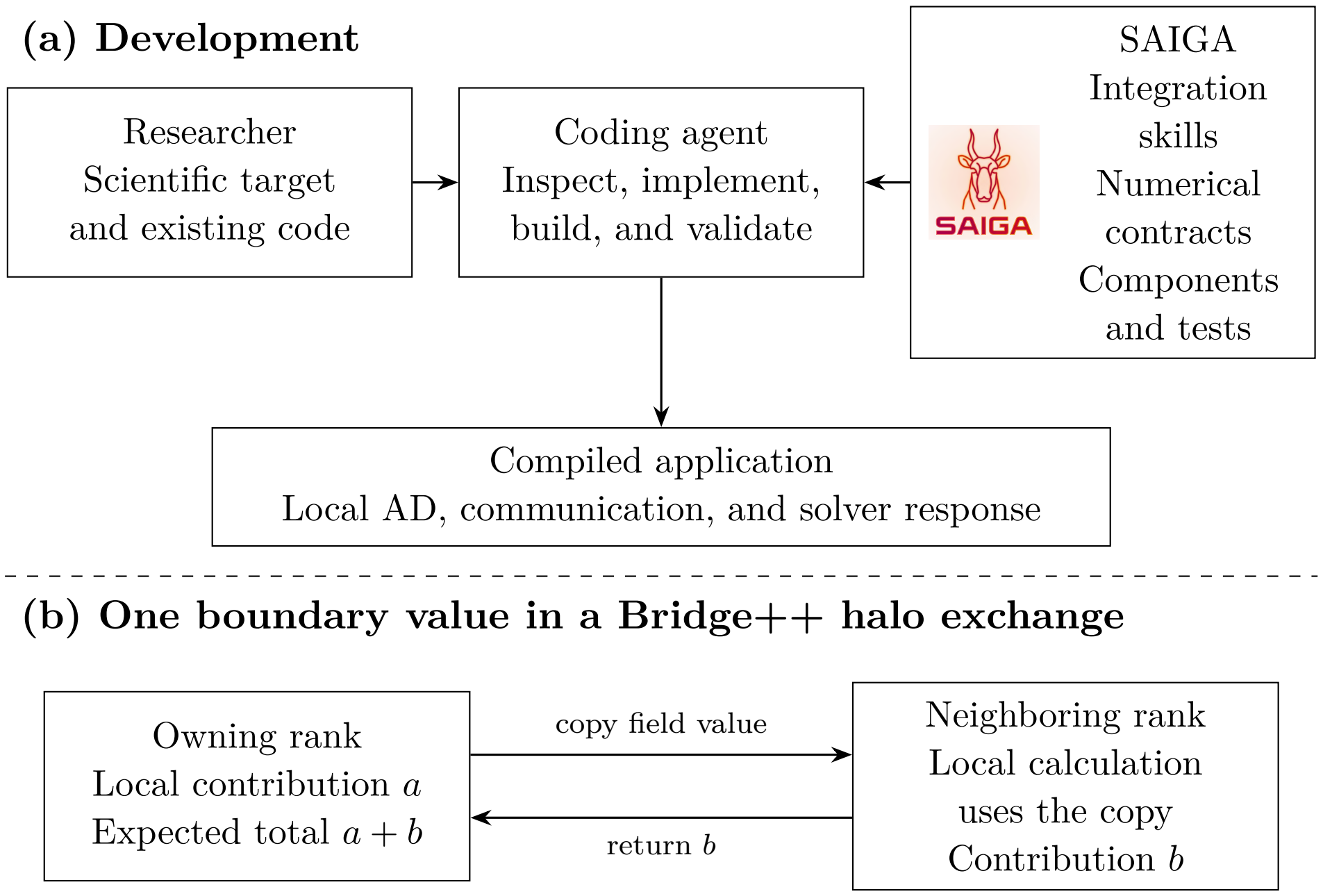

% Paragraph A1
The SAIGA development skill gives an agent derivative rules and test
conditions for checking their integration into an existing simulation.
The skill is a text file that links operations found in the application
to specifications and executable tests in SAIGAcore. A communication
operation leads to rules for returning derivative contributions to
their owners, together with checks of their destinations and accumulation.
A converged solve leads to rules for its response and instructions on
what to recompute in a finite-difference test. The agent identifies
the corresponding fields, communication calls, and solvers in the target
code and implements the checks with those interfaces
(Fig.~\ref{fig:saiga-architecture}).

% Paragraph A2
\revision{The Bridge++ halo exchange illustrates how a SAIGAcore
communication rule guides the design of a test for gradient accumulation.}
In the forward calculation a neighboring
rank receives a copy of a boundary value. \revision{In the reverse pass,
SAIGAcore's specification for reverse-mode communication (Spec.~050)
requires the derivative contribution from the copied boundary value
to be returned to the rank that owns the original value and added to
its gradient.}\footnote{SAIGAcore revision
\texttt{902116bf362d}, \path{spec/050-communication-adjoint.md},
contract C-PACK. The reference test in
\path{conformance/cases/halo-stencil/runtests.jl} checks the gradient
of a periodic field under one, two, and four partitions.}
The Bridge++ implementation calls its native exchange in the opposite
direction and adds the returned contribution to the sender's derivative
buffer. \revision{To detect overwriting, the test initializes the owning
rank's gradient buffer to a known nonzero value and checks that the
returned contribution is added to it (Fig.~\ref{fig:saiga-architecture}b).
With a zero initial value, addition and overwriting would give the same
result.}

% Paragraph A3
Once the extension is built, the simulation evaluates its derivatives
in compiled code. Enzyme generates derivatives of
local operations from their LLVM representation \cite{moses2020enzyme}.
For an in-place update, the reverse calculation must have access to any
overwritten values needed to evaluate the derivative, through storage
or recomputation. The application connects those derivatives to its own fields and to
rules for communication and solver response
\revision{(Appendix~\ref{app:converged-derivatives})}.
\revision{SAIGAcore also provides a Julia implementation of the
communication rules and an Enzyme binding. The development skill refers
to the corresponding language-specific specifications when guiding a
Julia integration.}

\section{Numerical tests for distributed derivatives}
\label{sec:contracts}
The skill calls for separate checks of communication destinations,
adjoint consistency, and the derivative of the complete calculation.
Labelled input components test which values reach each destination.
An inner-product identity then tests the reverse operation against
the forward operation. The destination check matters because a mutually
consistent pair of incorrect maps can satisfy that identity.
Finally, the complete derivative is compared with an independent
reference or finite differences, using multiple MPI decompositions.

A change of MPI partition exposes repeated counting of a physical
output. For example, a collective sum can leave a copy of the same
energy on every rank. Giving each copy unit weight in the reverse
calculation differentiates that energy once per rank. SAIGA's contract
identifies the copies as one physical output and specifies its seed.
The partition test checks whether the complete calculation respects
this choice (Appendix~\ref{app:numerical-rules}).

A finite-difference test of a converged observable must recompute the
dependent solution at each perturbed input. For the pseudofermion
action, the skill specifies a fixed source $\phi$ and a fresh fermion
solve at each displacement. The vectors held fixed inside the
derivative formula are therefore recomputed for this test.
For a self-consistent energy, the environment is reconverged.
The step size and solver tolerance are varied, and the primal and
response residuals are checked separately where a response solve is
required (Appendix~\ref{app:validation}).

A coefficient that makes an operator term vanish can still have a
nonzero derivative, so the skill includes tests at zero and small
coefficients. It instructs the agent to trace the coefficient through
prepared data and conditional branches, then compare the derivative
with fresh evaluations of the action. The target function must be
specified at any cutoff. This check is used for the clover coefficient
in Section~\ref{sec:ltk-clover}.

\section{Applications to TeNeS, Bridge++, and the Lattice Tool Kit}
\label{sec:applications}
\revision{We used ChatGPT 6 Astra high with the SAIGA development skill
for all three integrations. The application versions were TeNeS revision
\texttt{4f8e60554433}, Bridge++ 2.1.3, and LTK revision
\texttt{d1cb032f7851}.}\footnote{\url{https://github.com/cometscome/Lattice-Tool-Kit}.}
\revision{TeNeS and Bridge++ are C++ simulation codes designed to run on
supercomputers.}
TeNeS distributes tensor contractions across MPI ranks. Bridge++
partitions the space-time lattice among ranks that exchange link data
at subdomain boundaries. \revision{The LTK application is a serial
Fortran calculation. All three codes are open source and distributed
under the GNU General Public License, version~3. The three upstream
codebases contain about 22,000,
221,000, and 16,000 lines, respectively.}\footnote{\revision{At the versions specified in the main text,
TeNeS contains 22,131 lines in 125 files, Bridge++ contains 221,268 lines
in 922 files, and LTK contains 15,792 lines in 49 files. We count physical
lines, including comments and blank lines, in regular C++ source and
header files (\texttt{.cpp}, \texttt{.h}, \texttt{.hh}, and \texttt{.hpp})
under \texttt{src/} for TeNeS and Bridge++, and in tracked \texttt{.f}
files for LTK.}}

\revision{The three integrations combine Enzyme-generated derivatives
with explicit rules for library operations and converged solves
(Table~\ref{tab:ad-boundaries}). Source adaptations expose the numerical
routines and their active data to Enzyme; the response of a converged
solution is supplied by the equations in Appendix~\ref{app:converged-derivatives}.}

\begin{table}[!tbp]
\color{\revisioncolor}
\centering\footnotesize
\caption{Division of differentiation work in the three applications.
Explicit rules connect the generated derivatives to library operations
and converged solutions.}
\label{tab:ad-boundaries}
\setlength{\tabcolsep}{4pt}
\begin{tabular}{@{}p{0.11\linewidth}p{0.25\linewidth}p{0.26\linewidth}p{0.28\linewidth}@{}}
\hline
Application & Enzyme-generated derivatives & Source adaptations & Explicit rules and solver response \\
\hline
TeNeS & Normalized energy measurement and one CTM update, composed with registered tensor rules.
& Expose the measured energy; specialize ground-state CTM branches; retain tensor and derivative storage through the reverse pass.
& Distributed tensor contraction and reindexing; QR and SVD rules; matrix-free implicit CTM adjoint solve. \\[4pt]
Bridge++ & Gauge action and fixed-vector fermion functional, including the added plaquette term.
& Expose field data and derivative storage; resolve fixed virtual calls in the differentiated routines.
& Halo exchange and reduction adjoints; inverse-action identity for the fermion solve; force projection. \\[4pt]
LTK & Gauge action and Wilson--clover fixed-vector functional, including serial boundary updates.
& Pass COMMON data explicitly; make work arrays explicit; replace allocatable results with fixed-size arrays; remove clover cutoffs and rebuild active caches.
& Inverse-action identity for the fermion solve; force projection. No MPI rules are used in this serial case. \\
\hline
\end{tabular}
\end{table}

\subsection{TeNeS: gradients through a self-consistent tensor environment}
% Paragraph T1
TeNeS (Tensor Network Solver) uses tensor networks to approximate ground
states of two-dimensional quantum lattice models and calculate observables
such as their energy and magnetization \cite{motoyama2022tenes, MotomayaOYMAKK2025}.
TeNeS represents an infinite \revision{two-dimensional} lattice by repeating a unit cell of complex
site tensors. With the Hamiltonian fixed, we differentiate the real-valued,
normalized energy per site with respect to both the real and imaginary
parts of those tensors.
TeNeS approximates the contraction
of that infinite network with a set of corner transfer matrices (CTMs)
and edge tensors \cite{Baxter1968, NishinoO1996, OrusV2009, CorbozWVT2011}, collectively called the environment. It updates the environment by absorbing
successive layers of site tensors and truncating the enlarged boundary
to bond dimension $\chi$ \revision{using Corner Transfer Matrix Renormalization Group (CTMRG) method \cite{Baxter1968, NishinoO1996, OrusV2009, CorbozWVT2011}}. \revision{Changing the unit-cell tensors $A$ changes
every repeated copy and hence the environment.} Writing $C_*(A)$ for this environment, the energy we
differentiate is
\begin{equation}
 e(A)=\mathcal E(A,C_*(A)),\qquad C_*(A)=F(C_*(A),A),
 \label{eq:ctm-fixed-point}
\end{equation}
where $\mathcal E$ evaluates the normalized energy per site with a given
environment and $F$ denotes \revision{a single iteration of the CTMRG algorithm}. For a complex entry
$A_j=a_j+\mathrm{i}b_j$ of the unit-cell tensors, the gradient we compute is
\begin{equation}
 G_{A,j}=\frac{\partial e}{\partial a_j}
          +\mathrm{i}\frac{\partial e}{\partial b_j},\qquad
 \delta e=\operatorname{Re}\sum_j\overline{G_{A,j}}\,\delta A_j.
 \label{eq:tenes-gradient-definition}
\end{equation}
Both derivatives include the response of the converged environment
$C_*(A)$. We hold the Hamiltonian, site-tensor bond dimension $D$, and
environment bond dimension $\chi$ fixed.

% Paragraph T2
A single adjoint solve gives the response of the energy to every site-tensor
component with the environment still distributed over MPI ranks. Characteristic equations offer
another formulation of the environment response \cite{burgelman2026implicit}.
Following fixed-point differentiation for tensor networks
\cite{liao2019tensor,francuz2025stable}, the response of
Eq.~\eqref{eq:ctm-fixed-point} can be expressed as
\begin{equation}
 (I-F_C)^*\lambda=\mathcal E_C,\qquad
 G_A=\mathcal E_A+F_A^*\lambda.
 \label{eq:ctm-adjoint}
\end{equation}
\revision{Here, $\mathcal E_A$ and $\mathcal E_C$ are the partial gradients
of the energy with respect to the site and environment tensors,
respectively, with the other argument held fixed. All derivatives are
evaluated at the converged environment $C=C_*(A)$, and $\lambda$ is the
solution of the adjoint equation.}
$F_C$ and $F_A$ are the linearized CTM update maps, and $*$ denotes
the adjoint in the real inner product on complex tensors. The second term
in $G_A$ is the environment response missing from a fixed-environment
derivative. \revision{In the MPI calculations reported here, TeNeS uses
mptensor~\cite{morita2020mptensor} for distributed tensor operations, with
ScaLAPACK providing the underlying distributed linear algebra.
Enzyme differentiates the original energy measurement
and one CTM update, using registered rules for distributed tensor
operations, QR factorization, and singular-value decomposition (SVD).
The energy derivatives supply $\mathcal E_A$ and $\mathcal E_C$;
the reverse CTM update supplies the actions of $F_C^*$ and $F_A^*$.
The matrix-free adjoint solve keeps the environment and response vectors
in distributed form.} All components of the gradient follow from this single
solve, without a separate response equation for each component or storage
of the full convergence history. Appendix~\ref{app:ctm-derivation}
derives the adjoint equation and gives the complex gradient convention.

% Paragraph T3
The TeNeS gradient predicts the energy change under perturbations of the
site tensors at both $D=2$ and $D=4$. Table~\ref{tab:tenes-validation}
distinguishes these directional tests of the energy from the componentwise
comparison of two implementations. Appendix~\ref{app:tenes-conditions}
gives the input, residuals, and step-size dependence.
We are considering including this energy-gradient calculation in a future
public release of TeNeS.

\begin{table}[!tbp]
\centering
\small
\caption{TeNeS gradient checks. The finite-difference test uses three
normalized directions and three step sizes for each resource mode at
one and eight MPI ranks at $D=2$. The separate native $D=4$ check uses
three directions and the same step sizes on eight ranks. The componentwise
comparison measures agreement between SPEED and MEMORY over all
1024 complex gradient components at $D=4$.}
\label{tab:tenes-validation}
\begin{tabular}{p{0.40\linewidth}p{0.20\linewidth}p{0.27\linewidth}}
\hline
Comparison & Tensor dimensions & Maximum absolute difference \\
\hline
Adjoint vs. energy finite differences & $D=2$, $\chi=8$
 & $<2.35\times10^{-10}$ \\
Adjoint vs. energy finite differences & $D=4$, $\chi=16$
 & $<3.92\times10^{-10}$ \\
SPEED vs. MEMORY, all $1024$ complex components & $D=4$, $\chi=16$
 & $<2.23\times10^{-14}$ \\
\hline
\end{tabular}
\end{table}

% Paragraph T4
\revision{In the TeNeS calculation with one MPI rank} at $D=4$ and $\chi=16$, recomputing
intermediates reduced peak memory from 396 to 125 MiB and increased
runtime from 60 to 87 s. MEMORY recomputes edge, projector, and observable
intermediates that SPEED retains for the reverse calculation. The maximum
absolute difference between the two gradients was below $2.23\times10^{-14}$
over all 1024 complex components (Table~\ref{tab:tenes-validation}).
\revision{At eight MPI ranks} the corresponding per-rank peaks were 114 and 51 MiB.
Table~\ref{tab:tenes-cost} gives one measurement per configuration.

\begin{table}[!tbp]
\centering
\small
\caption{Time and peak resident memory of the TeNeS energy gradient for
the two-site $D=4$, $\chi=16$ benchmark. Memory is the maximum over the
per-rank peak values. Each row is a single measurement on one host.}
\label{tab:tenes-cost}
\begin{tabular}{lrrr}
\hline
Mode & MPI ranks & Time (s) & Memory (MiB) \\
\hline
SPEED & 1 & 60.33 & 395.68 \\
MEMORY & 1 & 87.05 & 125.46 \\
SPEED & 8 & 15.31 & 113.79 \\
MEMORY & 8 & 19.43 & 51.21 \\
\hline
\end{tabular}
\end{table}

\subsection{Bridge++: HMC with a modified fermion action}
% Paragraph B1
Bridge++ is a parallel C++ package for lattice quantum chromodynamics
(QCD) \cite{akahoshi2021bridge}. We use it to simulate $\mathrm{SU}(3)$
gauge fields coupled to fermions on a four-dimensional Euclidean lattice.
Its hybrid Monte Carlo (HMC) algorithm samples the gauge fields.
Each gauge link is a complex $3\times3$ matrix in
$\mathrm{SU}(3)$. The variation of the real-valued action under changes
of these matrices within $\mathrm{SU}(3)$ determines the force used
to propose a new configuration.
We asked the agent to use SAIGA to compute the gauge and
fermion contributions to this force by automatic differentiation.
The extension uses the gauge fields, conjugate-gradient (CG) solver,
and leapfrog integrator of Bridge++. Figure~\ref{fig:bridge-instructions}
reproduces the four user instructions from that session.

\begin{figure}[!tbp]
\centering
\begingroup
\newcommand{\instructionstage}[4]{%
  \fbox{\begin{minipage}{0.94\linewidth}
    \footnotesize
    \textbf{(#1) #2}\par\smallskip
    {\japanesefont\XeTeXlinebreaklocale "ja"%
     \XeTeXlinebreakskip=0pt plus 1pt
     #3\par}
    \smallskip
    #4\par
  \end{minipage}}%
}
\instructionstage{a}{Build preparation}{%
Bridge++にSAIGAを入れて自動微分化をやってみたいので、まず、Bridge++をダウンロードしてきてコンパイルできるか確かめたいです。
}{%
I would like to try integrating SAIGA into Bridge++ to enable automatic
differentiation, so first I would like to download Bridge++ and check
whether it can be compiled.
}
\par\smallskip$\downarrow$\par\smallskip
\instructionstage{b}{HMC setup with fermions}{%
次に、HMCを自動微分による力で計算できるようにしたいので、どのHMCが良いか考えます。フェルミオンはあったほうがいいですね。
}{%
Next, I would like to be able to run HMC with forces computed using automatic
differentiation, so let us consider which HMC setup would be suitable.
It would be better to include fermions.
}
\par\smallskip$\downarrow$\par\smallskip
\instructionstage{c}{Modification to test differentiation}{%
あと、本当に自動微分で実行しているか確認する、みたいな意図だと、入っていない機能とか些細な変更をした作用に対して自動微分を組むと良さそうですが、そのような意図で良さそうなセットアップを探して。
}{%
Also, to check that it really is using automatic differentiation, it seems
useful to implement automatic differentiation for a feature that is not
already included, or for an action with a small modification. Find a setup
that would be suitable for that purpose.
}
\par\smallskip$\downarrow$\par\smallskip
\instructionstage{d}{Implementation using SAIGA skills}{%
OK。では、SAIGAのスキルを使って、Bridge++に自動微分を実装し、HMCが自動微分による力で動くまでやってください
}{%
OK. Then use the SAIGA skills to implement automatic differentiation in
Bridge++, and carry the work through until HMC runs with forces computed
using automatic differentiation.
}
\endgroup
\caption{The four user instructions in the Bridge++ session, in Japanese
with English translations. In (c) we specified what the force test should
distinguish and asked the agent to choose the modification.}
\label{fig:bridge-instructions}
\end{figure}

% Paragraph B2
The agent chose a plaquette-dependent addition to the Wilson operator so
that changing a gauge link would introduce a new term in the fermion force.
The Wilson fermion operator describes quarks moving in that gauge field. We
represent the contribution of two equal-mass quark flavors to the
statistical weight by an auxiliary field $\phi$, called a pseudofermion.
During a molecular-dynamics trajectory $\phi$ is held fixed. The
forces are obtained by varying the links $U$ in the action
\begin{equation}
 S(U,\phi)=S_g(U)+\phi^\dagger
 [\revision{D_{\alpha,\lambda}}(U)^\dagger \revision{D_{\alpha,\lambda}}(U)]^{-1}\phi,
 \label{eq:bridge-action}
\end{equation}
where $S_g$ is the gauge action. Its derivative gives the gauge force.
The derivative of the second term gives the fermion force and depends
on how $\revision{D_{\alpha,\lambda}}$ varies with the links. The modification is
\begin{equation}
 \revision{D_{\alpha,\lambda}}=D_W+\lambda[q(x)+\alpha q(x)^2]I,\qquad
 q(x)=1-\frac{1}{18}\sum_{\mu<\nu}\operatorname{ReTr}U_{\mu\nu}(x).
 \label{eq:modified-operator}
\end{equation}
Here $D_W$ is the Wilson operator and $U_{\mu\nu}(x)$ is the ordered
product of link matrices around an elementary square (a plaquette)
in the $\mu\nu$ plane based at $x$. The coefficients $\lambda$ and $\alpha$
are fixed parameters. The extra term introduces a gauge-field dependence
absent from the original Wilson force. Differentiating the modified
operator, including $q(U)$, supplies that additional contribution.

% Paragraph B3
For the modified operator, the construction of Nagai, Tomiya, and Ohno
\cite{nagai2026llvm} gives the force from the converged solution of the
existing CG solver. With
$\chi=(\revision{D_{\alpha,\lambda}}^\dagger \revision{D_{\alpha,\lambda}})^{-1}\phi$ and
$\eta=\revision{D_{\alpha,\lambda}}\chi$, the fermion variation is
\begin{equation}
 \delta S_f=-2\operatorname{Re}
 \{\eta^\dagger(\delta \revision{D_{\alpha,\lambda}})\chi\}.
 \label{eq:fermion-variation}
\end{equation}
Enzyme generates the operator derivative with the solved vectors held
fixed; the CG iteration itself remains outside the AD calculation.
At the end of the trajectory a Metropolis test accepts or rejects the
proposal using the change in $H=T(P)+S(U,\phi)$, where $T(P)$ is the
kinetic energy of the auxiliary momenta. Appendix~\ref{app:force-derivation}
derives the scalar expression differentiated by AD.

% Paragraph B4
\revision{The AD force agrees with finite differences of the modified
pseudofermion action (Table~\ref{tab:modified-force}).}
\revision{These checks use a randomly generated gauge configuration on a
$4^4$ lattice. Table~\ref{tab:modified-force} compares directional
derivatives using a finite-difference step $h=10^{-4}$, with the links
perturbed along $\mathrm{SU}(3)$ as described in
Appendix~\ref{app:force-derivation}.}
We hold $\phi$ fixed and solve again at each displaced gauge field.
At $(\lambda,\alpha)=(0.04,0.3)$ the projected force agrees with the
central difference to a normalized error of $1.27\times10^{-8}$.
We then give the AD and Wilson routines the same solved vector $\chi$ and
compare the full force fields. \revision{The forces agree to rounding
precision for the unmodified Wilson action ($\lambda=\alpha=0$),
whereas the modified action gives
differences well above rounding error.}
Thus reusing the Wilson routine with the updated solution would miss part
of the force. The audit found no calls to the
original analytical force in the generated reverse functions, and runtime counters recorded calls to both AD
forces during HMC.

\begin{table}[!tbp]
\color{\revisioncolor}
\centering\small
\caption{Pseudofermion force on a $4^4$ lattice, one MPI rank, using a
finite-difference step $h=10^{-4}$ (Appendix~\ref{app:force-derivation}).
$d_{\rm AD}$ and $d_{\rm FD}$ are directional derivatives
and $\epsilon_d=|d_{\rm AD}-d_{\rm FD}|/(1+|d_{\rm AD}|)$.
The comparison excludes the gauge-action force.}
\label{tab:modified-force}
\begin{tabular}{rrrrr}
\hline
$\lambda$ & $\alpha$ & $d_{\rm AD}$ & $d_{\rm FD}$ & $\epsilon_d$ \\
\hline
0 & 0 & $-7.523102291$ & $-7.523102283$ & $9.210\times10^{-10}$ \\
0.04 & 0 & $-6.232520541$ & $-6.232520452$ & $1.234\times10^{-8}$ \\
0.04 & 0.3 & $-6.037836296$ & $-6.037836386$ & $1.271\times10^{-8}$ \\
$-0.02$ & 0.3 & $-8.532508697$ & $-8.532508682$ & $1.523\times10^{-9}$ \\
\hline
\end{tabular}
\end{table}

% Paragraph B5
The force from the modified operator drove a reversible HMC trajectory
and agreed across MPI partitions. Repartitioning the $4^4$ lattice over
one, two, and four ranks changed the force by at most $6.1\times10^{-16}$
in relative norm. At trajectory length $0.1$ we found a
molecular-dynamics reversibility error below $3\times10^{-16}$
\revision{(Table~\ref{tab:bridge-validation}).}
\revision{Increasing the number of leapfrog steps from four to eight
reduced the energy error by a factor of 3.995, consistent with the
second-order accuracy of the integrator.}

\begin{table}[!tbp]
\centering
\small
\caption{\revision{Checks of the Bridge++ HMC extension. Force and link
differences and reversibility errors are relative norms. The
reversibility test uses $\lambda=0.04$, $\alpha=0.3$, and trajectory
length $0.1$.}}
\label{tab:bridge-validation}
\begin{tabular}{p{0.40\linewidth}p{0.22\linewidth}p{0.25\linewidth}}
\hline
Check & Setting & Result \\
\hline
Force consistency across MPI decompositions & $4^4$; 1, 2, 4 ranks
 & $\leq 6.1\times10^{-16}$ \\
Final links: AD vs. analytical-force HMC & $8^4$; standard action
 & $\simeq 1.5\times10^{-16}$ \\
Molecular-dynamics reversibility & $4^4$, modified
 & $<3\times10^{-16}$ \\
\hline
\end{tabular}
\end{table}

% Paragraph B6
\revision{On a $16^4$ lattice with the unmodified Wilson fermion operator,
a trajectory with AD forces took about $1.4$ times as long as one with
analytical forces.}
With one rank, evaluating the forces alone took $3.15$ times as long
with AD, while a full trajectory including the CG solves and Metropolis
test took $1.38$ times as long. With four ranks on the same host, the
AD trajectory time fell to $6.924$ seconds (Table~\ref{tab:bridge-cost}).
These measurements compare complete implementations at zero modification
coefficients. The AD path still evaluates $q$, and the two builds use
different compiler optimizations (Appendix~\ref{app:bridge-conditions}).

\begin{table}[!tbp]
\centering\small
\caption{\revision{Bridge++ on a $16^4$ lattice with the unmodified Wilson
fermion operator ($\lambda=\alpha=0$), using one AMD EPYC 9554 host
and one physical core per rank.} Times are medians of seven samples.
Force times include both gauge and fermion force evaluation with fixed
solved vectors. Memory is the maximum over per-rank peak resident values.}
\label{tab:bridge-cost}
\begin{tabular}{lrrrr}
\hline
Forces & Ranks & Forces (s) & Trajectory (s) & Memory (MiB) \\
\hline
Analytical & 1 & 0.3288 & 16.261 & 770.0 \\
AD         & 1 & 1.0365 & 22.489 & 2718.9 \\
Analytical & 4 & 0.1103 & 4.929  & 206.5 \\
AD         & 4 & 0.3618 & 6.924  & 697.6 \\
\hline
\end{tabular}
\end{table}

\subsection{Lattice Tool Kit: differentiating the clover coefficient}
\label{sec:ltk-clover}
The Lattice Tool Kit is a Fortran toolkit for lattice QCD calculations
with $\mathrm{SU}(3)$ gauge fields on a four-dimensional Euclidean lattice
\revision{\cite{choe2002ltk}}.
\revision{We used AD to differentiate the pseudofermion action for
clover-improved Wilson fermions with respect to the clover coefficient,
at fixed gauge field $U$ and pseudofermion field $\phi$.}
\revision{The action and fermion operator are
\begin{equation}
 \begin{aligned}
 S_f(U,c_{\rm SW};\phi)
   &=\phi^\dagger[D^\dagger D]^{-1}\phi,\\
 D(U,c_{\rm SW})&=D_W(U)+c_{\rm SW}C(U),
 \end{aligned}
 \label{eq:ltk-clover-action}
\end{equation}
where $D_W$ is the Wilson operator and $C(U)$ is the clover correction
per unit coefficient, so that $\partial D/\partial c_{\rm SW}=C(U)$.}
The operator and fermion fields are complex; the differentiation variable
$c_{\rm SW}$ and the action $S_f$ are real.
With $\chi=(D^\dagger D)^{-1}\phi$ and $\eta=D\chi$ from the LTK solver,
Eq.~\eqref{eq:fermion-variation} then gives
\begin{equation}
 \left.\frac{\partial S_f}{\partial c_{\rm SW}}\right|_{U,\phi}
 = -2\operatorname{Re}\{\eta^\dagger C(U)\chi\}.
\end{equation}

Setting $c_{\rm SW}=0$ removes the clover term from the operator but
leaves $C(U)$ in its derivative. The original LTK operator skipped the
clover calculation for $|c_{\rm SW}|\leq 10^{-3}$, and its force routine
used a cutoff of $10^{-5}$. We removed both cutoffs to implement the
operator above continuously through zero. The differentiated Fortran
routine rebuilds the clover term from $U$ and $c_{\rm SW}$ so that
Enzyme sees its dependence on either input.
\revision{This case led us to add explicit tests at zero and small
coefficients to the skill, together with checks that prepared operator data
retain their dependence on active parameters.}

On the $4^4$ test configuration, AD gave a slope of $3.91959$ at
$c_{\rm SW}=0$. We held $U$ and $\phi$ fixed and repeated the fermion
solve at $c_{\rm SW}=\pm 10^{-4}$. The central difference agreed to a
normalized error of $1.02\times10^{-10}$ using the definition in
Table~\ref{tab:modified-force}. At $c_{\rm SW}=1$, where the clover term
also contributes to the gauge-field derivative, the maximum absolute
difference between the AD and analytical forces was $1.55\times10^{-15}$
in the serial HMC test.

\revision{In a separate serial LTK calculation, we used the same SAIGA
development skill with Claude Opus 5.5 to implement the gauge and
fermion forces in HMC by AD. The calculation used the Wilson gauge
action and clover-improved Wilson fermions. With
$c_{\rm SW}=1.5612$ held fixed, we checked both forces against finite
differences along gauge-link perturbations. For the fermion force, we
repeated the solve at each perturbed gauge field.}

\section{Discussion}
\label{sec:discussion}
\label{sec:reproducibility}
% Paragraph D1
\revision{The equation satisfied by the converged state determines whether
its response requires an additional solve. In TeNeS, changing a site
tensor also changes the fixed point of the CTM update. Differentiating
one update gives the linear map for an adjoint solve that recovers the
environment contribution to the energy gradient
\cite{liao2019tensor,francuz2025stable}. The time--memory trade-off
observed in TeNeS suggests that the preferred implementation will depend
on the available hardware and problem size.}

\revision{For the pseudofermion action, the inverse-operator identity
expresses the derivative in terms of the vectors already obtained from
the fermion solve. We used the same rule to differentiate the
pseudofermion action with respect to the gauge field in Bridge++ and
the clover coefficient in LTK.
In Eq.~\eqref{eq:fermion-variation}, the choice of variable enters
through the variation of the fermion operator, $\delta D$
\cite{nagai2026llvm}. In Bridge++, varying a link also varies the
plaquettes that contain it. Even with the same solved vector,
the Wilson force routine misses this contribution. In LTK we held the gauge field fixed
and varied $c_{\rm SW}$, giving $\delta D=C(U)\,\delta c_{\rm SW}$.
This accounts for the nonzero slope of the action on our test
configuration even at $c_{\rm SW}=0$.}

The validation procedure can be specified before the new operator is
chosen. In Bridge++ we asked for an action change whose force the
existing routine would miss, and the agent selected the plaquette term.
The SAIGA skill supplied the requirement to check the physical action
with a fixed source and a fresh solve at each perturbation. That
requirement also applies when the clover coefficient varies in LTK.
Thus the choice of test includes reusable knowledge about the observable,
even as the agent adapts its implementation to a different code.

\revision{We plan to develop additional SAIGA skills for automated
performance optimization of differentiated simulation codes.
These skills would guide agents through profiling, code modification,
and benchmarking, using the derivative tests to check that performance
changes preserve the computed gradients.}

\section{Conclusions}
\label{sec:conclusions}
% Paragraph C1
Using the SAIGA skill, we integrated and numerically verified automatic
differentiation in two existing MPI-parallel C++ codes and a serial
Fortran code. In TeNeS and Bridge++, the derivatives enter the
applications' distributed tensor and gauge-field calculations.
The skill makes the choice of test inputs, fixed quantities, and
required recomputations available with the derivative rules.
The fermion differentiation rule used in Bridge++ also gives the
response to the clover coefficient in LTK. In the Bridge++ session,
we left even the choice of fermion operator to the agent. It chose
a modification and ran parallel HMC with the resulting force, whose
prediction was checked by independently evaluating the modified action
on perturbed gauge fields.

\section*{Acknowledgment}
This work was supported by JST, ARiSE, Japan Grant Number JPMJAR2633.
This work was also supported by JST BOOST, Japan Grant Number JPMJBY24F1.
Additional support came from JSPS KAKENHI Grant Numbers JP26K00651 and
JP25K07287 and from the MEXT Grant-in-Aid for Transformative Research
Areas (A), Foundation of ``Machine Learning Physics''
(MEXT KAKENHI Grant Numbers JP22H05111 and JP22H05114),
MEXT Next-Generation Computational Science Global Reach \& Innovation Program Japan Grant Number JPMXP1920260301.
T.O. was supported by the Center of Innovations for Sustainable Quantum AI (JST Grant No. JPMJPF2221).

\revision{We used OpenAI's ChatGPT 6 Astra high with the SAIGA development
skill for the three main applications. In a separate LTK calculation,
we used the same skill with Anthropic's Claude Opus 5.5.
For manuscript preparation, we used ChatGPT 6.2 Astra high to help
organize the paper and to draft and revise the English text.}
We reviewed the drafts,
directed the revisions, and take responsibility for the scientific content.

\appendix
\section{Derivatives through converged calculations}
\label{app:converged-derivatives}
\subsection{Implicit differentiation of the CTM environment in TeNeS}
\label{app:ctm-derivation}
The derivative of the TeNeS energy includes the change of the environment
needed to restore self-consistency after a site tensor changes. Let $A$
denote the site tensors, $F(C,A)$ one CTM update, and $C_*$ the converged
environment for the given $A$. The energy is $e(A)=\mathcal E(A,C_*)$,
with $C_*=F(C_*,A)$. Following the fixed-point differentiation of
Liao et al.~\cite{liao2019tensor}, consider a perturbation $\delta A$
at fixed Hamiltonian and tensor dimensions. Linearizing the fixed-point
equation on a differentiable branch gives
\begin{equation}
 \delta C=F_C\,\delta C+F_A\,\delta A,\qquad
 (I-F_C)\delta C=F_A\,\delta A,
 \label{eq:ctm-tangent}
\end{equation}
where both partial derivatives of $F$ are evaluated at $(C_*,A)$.
This equation expresses how the converged tensors respond to one direction
$\delta A$.

For a scalar energy, an adjoint equation eliminates $\delta C$ for every
direction at once. Use the real inner product on complex tensor entries,
$(X,Y)_{\rm R}=\operatorname{Re}\sum_j\overline{X_j}Y_j$, and let $*$
denote the adjoint with respect to this product. The partial gradients
of $\mathcal E$ satisfy
\begin{equation}
 \delta e=(\mathcal E_A,\delta A)_{\rm R}
          +(\mathcal E_C,\delta C)_{\rm R}.
\end{equation}
\revision{If the adjoint equation
$(I-F_C)^*\lambda=\mathcal E_C$ admits a solution $\lambda$,
Eq.~\eqref{eq:ctm-tangent} gives}
\begin{equation}
 (\mathcal E_C,\delta C)_{\rm R}
   =(\lambda,(I-F_C)\delta C)_{\rm R}
   =(F_A^*\lambda,\delta A)_{\rm R}.
\end{equation}
Thus $G_A=\mathcal E_A+F_A^*\lambda$, with
$G_A=\partial e/\partial\operatorname{Re}A+
\mathrm{i}\,\partial e/\partial\operatorname{Im}A$ component by component.
The first term differentiates the energy at fixed environment. The second
accounts for reconvergence and supplies the correction for every component
from the same $\lambda$.

In TeNeS, reverse differentiation of one CTM update supplies the action
of $F_C^*$ on each trial vector of the matrix-free GMRES solve. The
calculation retains the environment, Krylov vectors, and output gradient
as distributed tensors.

\revision{The CTM projectors are differentiated together with the update,
including their dependence on the retained singular vectors and values.
The CTM update uses SVD followed by truncation; the reverse
rules propagate through both the factorization and the selection of the
retained components. In taking this derivative, we assume that the
truncation procedure depends smoothly on the input tensors, with a fixed
truncation dimension and no change in the decisions based on numerical
thresholds. This assumption may break down when a retained singular value
crosses a discarded one.}

\revision{The SVD binding uses explicit thresholds to select its tangent
formulas. For $X=USV^\dagger$, with $S=\operatorname{diag}(s_i)$, write
$H=U^\dagger\delta X V$, $\Omega_U=U^\dagger\delta U$, and
$\Omega_V=V^\dagger\delta V$. The default numerical rank threshold is
$\tau=10^{-13}s_{\max}$; inverse singular-value factors are set to zero
for $s_i\leq\tau$. For $i\ne j$ with at least one singular value above
$\tau$, the separated-pair formulas are
\begin{equation}
 (\Omega_U)_{ij}
 =\frac{s_j H_{ij}+s_i\overline{H_{ji}}}{s_j^2-s_i^2},\qquad
 (\Omega_V)_{ij}
 =\frac{s_i H_{ij}+s_j\overline{H_{ji}}}{s_j^2-s_i^2}.
 \label{eq:svd-separated-pair}
\end{equation}
When $|s_j^2-s_i^2|<10^{-12}\max(s_i,s_j)^2$, the binding instead uses
\begin{equation}
 (\Omega_U)_{ij}
 =\frac{H_{ij}-\overline{H_{ji}}}{4s_i},\qquad
 (\Omega_V)_{ij}=-(\Omega_U)_{ij}.
 \label{eq:svd-close-pair}
\end{equation}
The implementation evaluates Eq.~\eqref{eq:svd-close-pair} separately
for $(i,j)$ and $(j,i)$, so for distinct singular values within this
threshold the two entries are anti-Hermitian partners only up to a
relative discrepancy of order $|s_i-s_j|/\max(s_i,s_j)$.
The forward Jacobian--vector product (JVP) accepts this branch only if
$|H_{ij}+\overline{H_{ji}}|\leq10^{-7}\|\delta X\|_{\max}$, where
$\|\cdot\|_{\max}$ is the largest absolute matrix entry.
For $s_i>\tau$, $\delta s_i=\operatorname{Re}H_{ii}$ and the phase
convention is $(\Omega_U)_{ii}=\mathrm{i}\operatorname{Im}H_{ii}/s_i$,
$(\Omega_V)_{ii}=0$. In the numerical null block, these entries and the
singular-value tangents are set to zero; the JVP checks the corresponding
entries of $H$ against the same relative tolerance. Rectangular
complement terms use the thresholded inverse of $S$, and the JVP checks
reconstruction of $\delta X$ to relative tolerance $10^{-7}$.}

\revision{The reverse binding transposes these formulas for the selected
branches, without running the direction-dependent rejection tests of the
JVP. Applying Eq.~\eqref{eq:svd-close-pair} to distinct singular values
or treating small positive values as zero is a thresholded approximation,
whose accuracy for the original observable requires numerical checks.}

\revision{The energy tests in Table~\ref{tab:tenes-validation} used
complex site tensors with added noise. We did not explicitly evaluate
the minimum gaps between retained singular values or between retained
and discarded singular values in these tests.}

\revision{The differentiation rules registered with Enzyme for QR and
SVD specify how the decomposition factors change under an input
perturbation, including a convention for their gauge freedom.}

\revision{Gauge freedom in the CTM environment corresponds to basis
changes on its internal bond indices while keeping the site tensors
fixed \cite{francuz2025stable,burgelman2026implicit}.
In the present implementation, we do not explicitly align the gauges
of the environment tensors between successive CTMRG iterations or
project gauge zero modes out of the response equation.
For the states in Table~\ref{tab:tenes-validation}, we check convergence
of the environment tensor elements and the residual of the adjoint
equation. We also compare the energy derivatives with
finite differences, reconverging the environment tensors to the
prescribed tolerance at each perturbed set of site tensors.}

\subsection{Automatic differentiation of the HMC force in Bridge++}
\label{app:force-derivation}
The pseudofermion force can be obtained by differentiating a single
application of the fermion operator after the linear solve.
\revision{We follow the derivation in Sec.~S3 of the Supplemental Material
of Ref.~\cite{nagai2026llvm}, applying it to the modified operator}
$D=\revision{D_{\alpha,\lambda}}(U)$ in Eq.~\eqref{eq:modified-operator}. Set $M=D^\dagger D$.
At fixed pseudofermion field $\phi$, the action is
$S_f=\phi^\dagger M^{-1}\phi$. For invertible $M$, varying $MM^{-1}=I$
gives $\delta M^{-1}=-M^{-1}(\delta M)M^{-1}$. With $M\chi=\phi$ and
$M^\dagger=M$, this yields
\begin{equation}
 \delta S_f=-\chi^\dagger(\delta M)\chi,\qquad
 \delta M=(\delta D)^\dagger D+D^\dagger(\delta D).
\end{equation}
Setting $\eta=D\chi$, the two terms in $\chi^\dagger(\delta M)\chi$
are complex conjugates for a real variation of the gauge field. Hence
$\delta S_f=-2\operatorname{Re}\{\eta^\dagger(\delta D)\chi\}$,
as in Eq.~\eqref{eq:fermion-variation}.

This identity determines exactly which quantities are active in AD.
At the current field $U_0$, compute $\chi_0$ with CG and form
$\eta_0=\revision{D_{\alpha,\lambda}}(U_0)\chi_0$. For a trial field $V$ define the real
scalar
\begin{equation}
 b(V;U_0)=-2\operatorname{Re}
      \{\eta_0^\dagger \revision{D_{\alpha,\lambda}}(V)\chi_0\}.
\end{equation}
At $V=U_0$ the first variation of $b$ with respect to $V$ equals
$\delta S_f$. Enzyme differentiates $b$ with $\chi_0$ and $\eta_0$ fixed
because the inverse-operator identity has already included the response
of the solve. Its derivative passes through $q(V)$ in the modified
operator, including the term proportional to
$\lambda[1+2\alpha q(x)]\,\delta q(x)$ at site $x$.

Bridge++ uses this derivative in molecular dynamics while evaluating the
physical action in $H=T(P)+S_g+S_f$. The gauge contribution follows by
differentiating $S_g$. The communication adjoints return contributions to
the owning links, and the projection expresses the force in Bridge++'s
traceless anti-Hermitian momentum convention. An independent check varies
a link along $U(t)=\exp(tX)U_0$, with $X$ traceless and anti-Hermitian.
The finite difference uses the physical action and a fresh solve at each
perturbed field. It therefore tests the derivative of the inverse action,
including the dependence represented by the fixed-vector construction.

\section{State and communication rules}
\label{app:numerical-rules}
For a real scalar objective $L$, a cotangent $\bar y$ represents the
sensitivity to an intermediate value $y$. With independent source and
destination variables, reversing $y\leftarrow f(x)$ adds
$J_f(x)^*\bar y$ to $\bar x$ and consumes the destination cotangent.
For $y\leftarrow y+f(x)$, the contribution to $x$ is the same, but
$\bar y$ also propagates to the previous destination and must be retained.
SAIGA records this distinction with aliasing and lifetime conditions so
that reused arrays and receive buffers represent the sequence of updates
in the application.

For a halo value copied to another rank, the reverse operation returns
the accumulated sensitivity and adds it to that of the owning data. An
overwritten receive buffer has its cotangent consumed. Output replication
requires a separate convention. If a single logical objective $L$ is
replicated on $P$ ranks, unit cotangents on every replica differentiate
$\sum_{r=1}^{P}L=P L$; seeding one replica differentiates $L$.
A sum of distinct local contributions has its own corresponding seed
convention. Separating these choices allows a change in decomposition
to test whether the intended physical derivative is preserved.

Adapters connect these rules to application-owned fields, sensitivities,
and communication interfaces. SAIGA also provides selected complex-linear-algebra
components with Julia, C++, and Fortran interfaces. The C++
applications studied here use implementations suited to their own
representations. Source adaptation and separate compilation expose the
required local operations to Enzyme while keeping the original physical
quantity as the forward reference.

\section{Validation and benchmark conditions}
\label{app:validation}
\subsection{Independent derivative checks}
For a scalar calculation $f(x)$ and a direction $v$, we compare the
reverse derivative with the central difference
\begin{equation}
 d_{\mathrm{FD}}(h)=\frac{f(x+h v)-f(x-h v)}{2h}.
 \label{eq:directional-fd}
\end{equation}
The perturbed calculations recompute all dependent quantities, including
converged solutions. Multiple step sizes help distinguish truncation,
roundoff, and residual errors. Adjoint identities test the consistency
of forward and reverse operations at the component level. The central
differences test the assembled derivative against the original
physical observable.

\subsection{TeNeS environment response and resource modes}
\label{app:tenes-conditions}
The lattice, Hamiltonian, bond dimension, and environment dimension are
fixed when differentiating $e(A)$. State preparation or optimization that
produced $A$ lies outside this derivative. The gradient convention, adjoint solve,
and convergence checks are given in Appendix~\ref{app:ctm-derivation}.

At $D=2$, $\chi=8$, the independent derivative check uses three normalized
tensor directions at $h=10^{-4}$, $10^{-5}$, and $10^{-6}$ for each of
SPEED and MEMORY at one and eight ranks. The $D=4$, $\chi=16$ comparison
covers all $1024$ complex gradient components between the two modes.
MEMORY recomputes edge, projector, and observable intermediates used in
the reverse calculation. Resource measurements use a two-site
$D=4$, $\chi=16$ system, with one measurement per configuration on one
host. Memory is the maximum over per-rank peak resident values, which
does not measure simultaneous total node memory.

\revision{The derivative tests use unoptimized complex site tensors on a
$2\times1$ unit cell, with physical dimension two. For each site, the
tensor entries are initialized as
\begin{equation}
 A^\sigma_{lrud}=
 \begin{cases}
 a_\sigma, & l=r=u=d=0,\\
 0.15\bigl(\xi^\sigma_{lrud}+\mathrm{i}\zeta^\sigma_{lrud}\bigr),
 & \text{otherwise},
 \end{cases}
 \qquad (a_0,a_1)=(1,0.5),
\end{equation}
where $l,r,u,d$ label the four virtual indices and $\sigma=0,1$ is the
physical index. The real and imaginary random components are drawn
independently from the uniform distribution on $[-1,1]$. The site
tensors are not optimized before the derivative tests.} The one-site Hamiltonian
has diagonal $(-0.2,0.2)$ and upper off-diagonal entry $-0.3+0.1\mathrm{i}$.
The two-site term has diagonal $(-0.7,0.7,0.7,-0.7)$ on horizontal bonds. \revision{This corresponds to an Ising model in a magnetic field pointing in a general direction.}

\revision{For the eight-rank $D=4$ test, the component fixed-point residual
was $5.18\times10^{-12}$, and the adjoint residual was
$4.19\times10^{-11}$. Both satisfied the prescribed tolerances of
$10^{-9}$ and $10^{-10}$, respectively.}

\begin{table}[!tbp]
\centering\small
\caption{Adjoint directional derivatives and absolute differences from
central differences at three displacements. The first three rows are the
one-rank SPEED test at $\chi=8$. The last three are the independent
eight-rank native benchmark at $\chi=16$. The normalized directions 0, 1, and 2 perturb real, imaginary, and both
parts of the tensor entries, respectively.}
\label{tab:directions}
\begin{tabular}{rr r rrr}
\hline
$D$ & Direction & Adjoint & $h=10^{-4}$ & $10^{-5}$ & $10^{-6}$ \\
\hline
2 & 0 & $0.0021671296$ & $7.86\times10^{-11}$ & $4.09\times10^{-11}$ & $3.68\times10^{-11}$ \\
2 & 1 & $-0.0137032337$ & $9.58\times10^{-11}$ & $1.25\times10^{-11}$ & $2.35\times10^{-10}$ \\
2 & 2 & $-0.0082469094$ & $1.23\times10^{-10}$ & $1.62\times10^{-11}$ & $1.39\times10^{-10}$ \\
4 & 0 & $-0.0059363674$ & $5.80\times10^{-12}$ & $3.74\times10^{-11}$ & $2.54\times10^{-10}$ \\
4 & 1 & $0.0041619158$ & $5.54\times10^{-12}$ & $7.76\times10^{-12}$ & $3.92\times10^{-10}$ \\
4 & 2 & $-0.0012505504$ & $7.77\times10^{-12}$ & $5.55\times10^{-11}$ & $2.94\times10^{-10}$ \\
\hline
\end{tabular}
\end{table}

Table~\ref{tab:directions} reports the directional checks recorded in
\path{directions.csv} for each run. The TeNeS integration repository
contains the inputs and replay commands in \path{benchmarks/native-energy/README.md}.
The SPEED and MEMORY benchmark archive is identified by Git blob
\texttt{9329578bcd80} in revision \texttt{e3ef70db9ff6}
of that repository.\footnote{\url{https://github.com/cometscome/TeNeS_SAIGA}}
The resource measurements use one BLAS and OpenMP thread per rank.

\subsection{Bridge++ force and trajectory calculations}
\label{app:bridge-conditions}
\revision{The Bridge++ checks and timing runs start from randomly
generated gauge fields. The native \texttt{Field\_G::set\_random} routine
generates Gaussian matrix entries and reunitarizes each link to
$\mathrm{SU}(3)$. We use \texttt{RandomNumbers\_Mseries} with seed
1234567. The $4^4$ force and reversibility checks use this initial
configuration, and the $8^4$ and $16^4$ runs use the same initialization
procedure on their respective lattices.}

The Bridge++ validation script \path{run-validation.sh} runs the
modified-action checks on one, two, and four MPI ranks. The one-rank
output \path{results/mpi1-validation.log} supplies
Table~\ref{tab:modified-force}. For the modified-action
trajectories, the native refresh draws a Gaussian field $\xi$ and forms
$\phi=\revision{D_{\alpha,\lambda}}^\dagger\xi$. The Hamiltonian uses the inverse action
in Eq.~\eqref{eq:bridge-action} at fixed $\phi$.
\revision{The run manifest \path{results/provenance.txt} records the local
SAIGAcore checkout HEAD, \texttt{902116bf362d}, along with Clang/LLVM
21.1.8, Enzyme \texttt{6d31bfedec02}, and hashes of the source files and
binaries. During development on 7 December 2026, the agent read an
updated working-tree copy of \path{spec/profiles/inverse-quadratic-action-v0.md}.
The session's recorded contents match Git blob \texttt{fa2731f690e9},
published in SAIGAcore revision
\href{https://github.com/cometscome/SAIGAcore/commit/5ac7e9cf4f01a6851ae239c48561980fadbf7661}{\texttt{5ac7e9cf4f01}}.
That document requires a fixed source, a fresh solve and refreshed caches
at each perturbation, and tests at zero and small coefficients.
The recorded checkout HEAD therefore does not identify the full
working-tree instructions used in the session.} The MPI runs used
Open MPI 5.0.8. The analytical library was built with \texttt{-O3} and
the differentiated kernels from \texttt{-O1} IR followed by \texttt{-O2}.

The denominator in Eq.~\eqref{eq:modified-operator} accounts for six
plaquettes and three colors. The real diagonal modification is gauge
invariant and preserves $\gamma_5$-Hermiticity; $\lambda=0$ recovers $D_W$.
The derivative includes $q(U)$ with $\lambda$ and $\alpha$ fixed.
Enzyme differentiates $-2\operatorname{Re}(\eta^\dagger
\revision{D_{\alpha,\lambda}}(U)\chi)$ with the solved vectors held fixed. A separately
recomputed relative solve residual must be below $10^{-10}$.
Communication adjoints and projection onto the momentum Lie algebra
complete the force. Directional finite differences perturb the links
along \revision{$\mathrm{SU}(3)$}, hold $\phi$ fixed, and solve the inverse-action problem
again for each perturbed field.

The $16^4$ timing comparison uses the Wilson action at $\beta=5.5$,
$\kappa=0.12$, $\lambda=\alpha=0$, and a trajectory of length $0.1$
divided into five leapfrog steps. Each rank uses one physical core on
one AMD EPYC 9554 host.
\revision{Force timings use the initial random configuration. For the
trajectory timings, one complete HMC trajectory is run as a warm-up,
followed by seven consecutive timed trajectories. The analytical and
AD runs use the same initial gauge field and random-number seeds.}
Times are medians of seven samples and include
linear solves, force evaluation, field updates, and the Metropolis test;
compilation and independent validation are excluded. The flexible AD
path retains the $q$ calculation at zero coefficient, and the analytical
and AD paths use different optimization pipelines. The timing comparison
is therefore between these complete implementations.

\clearpage
\bibliographystyle{ptephy-saiga}
% Reference-format revisions; use revisioncolor=black for a clean copy.
\begingroup
\color{\revisioncolor}
\bibliography{references}
\endgroup
\end{document}